\documentclass[conference]{IEEEtran}
\IEEEoverridecommandlockouts
\usepackage{cite}
\usepackage{amsmath,amssymb,amsfonts}
\usepackage{algorithmic}
\usepackage{graphicx}
\usepackage{textcomp}
\usepackage{xcolor}
\usepackage{float} % for H option
\usepackage[caption=false,font=footnotesize]{subfig}
\usepackage{comment}
\usepackage{hyperref}       % to use the \autofer{} command
\hypersetup{
    colorlinks=true,
    linkcolor=black,    % color of internal links (sections, pages, etc.)
    urlcolor=black,       % color of external links (URLs)
    citecolor=black     % color of citation links
}
\usepackage{stfloats}       % allows us to use the [!b] placement specifier to force figures to appear at the bottom of the current page

\def\BibTeX{{\rm B\kern-.05em{\sc i\kern-.025em b}\kern-.08em
    T\kern-.1667em\lower.7ex\hbox{E}\kern-.125emX}}
\begin{document}

\title{Non-Intrusive Stability Enforcement for Power Transmission Systems with IBRs\\

\thanks{This work was partly supported by the U.S. National Science Foundation (NSF) Grants ECCS-2328205 and ECCS-2540300.}
}

\author{\IEEEauthorblockN{Imasha Balahewa,\,Lars Bjorndal,\,Chris Mi,\,and Tong Huang}
\IEEEauthorblockA{\textit{Department of Electrical and Computer Engineering} \\
\textit{San Diego State University}\\
San Diego, USA \\
Email: \texttt{\{ibalahewa4996,\,lbjorndal,\,cmi,\,thuang7\}@sdsu.edu}}}

\maketitle

\begin{abstract}
The integration of utility-scale grid-forming (GFM) inverter-based resources (IBRs) such as solar, wind, and battery storage into power transmission systems with synchronous generators (SGs) can introduce adverse dynamic interactions even when individual inverter-based resources exhibit stable operation in islanded mode. This paper proposes a non-intrusive stability enforcement interface (SEI) for transmission systems to mitigate these interactions and enhance stability without modifying the internal controllers of the IBRs or communicating with the rest of the system. The SEI uses local terminal voltage and current measurements and the $\mathcal{L}_2$ gain of the IBR to enforce output-feedback passivity at the IBR terminal. This design does not require detailed knowledge of the IBR's proprietary control architecture and parameters. The performance of the SEI is evaluated using detailed electromagnetic-transient (EMT) simulations of a modified IEEE 39-bus system comprising a mix of SGs and IBRs implemented in PSCAD. This study considers a motivating case in which a GFM IBR in stable islanded operation produces growing oscillations when integrated into its host transmission system even with proper synchronization. Simulation results show that introducing the SEI at the IBR terminals suppresses these growing oscillations. 
\end{abstract}

\begin{IEEEkeywords}
inverter-based resources, transmission systems, stability enforcement, non-intrusive interface, output-feedback passivity
\end{IEEEkeywords}

\section{Introduction}
\label{sec:intro} 

Utility-scale solar/wind and battery storage systems are increasingly integrated into transmission networks through power electronic converters to support the decarbonization of power grids. These resources are inverter-based. Dynamic interactions among IBR controllers, SGs, and the transmission network can cause undesired growing oscillations that lead to large-scale blackouts. Several real-world events have demonstrated such adverse IBR-grid interactions. Reference \cite{SSO_IBR} describes numerous subsynchronous oscillation events associated with wind and solar power plants connected to weak grids or series compensated transmission networks; for example, a Type 4 wind power plant in Texas experienced $4$~Hz oscillations following a transmission line outage in 2011. In 2021, 19 Hz power system oscillations persisted for about 37 minutes in the IBR-rich West Murray Zone of the Australian transmission system \cite{AEMO2023WestMurray}. A 2025 North American Electric Reliability Corporation (NERC) report \cite{NERC2025IBROscillation} describes system-wide oscillations during the commissioning of hybrid battery energy storage and solar power plants due to IBR controller integration issues. These events show that adverse interactions involving IBRs can affect not only individual plants but also interconnected transmission systems.   

There is a large body of literature that addresses stability assessment and enforcement for transmission systems with IBRs. Stability assessment evaluates if the system remains stable under different configurations and operating conditions, while stability enforcement modifies system behavior through various means such that the required stability conditions are met \cite{impedance_SA,SEI_paper}. Stability can be assessed using system-level model-based, impedance-based, and passivity-based methods. System-level model-based methods use detailed dynamic system models for time-domain simulations \cite{timedomain_SA} or eigenvalue analysis \cite{impedance&eigval_SA} in order to assess stability. Impedance-based methods analyze small-signal stability using the terminal impedance/admittance representation of the system, which can be derived analytically or from terminal measurements \cite{impedance&eigval_SA, impedance_SA}.
% , where measurement-based identification does not require information about detailed controller models. 
Passivity-based stability assessment is formulated in different ways in the literature. For example, \cite{passivity_ipAdmittance_SA} uses the passivity properties of the voltage source converter input admittance to determine if it leads to destabilization. Reference \cite{passivity_txsys} presents a passivity-based framework that models the network as a passive multivariable system and applies decentralized passivity conditions to analyze the stability of the interconnected system. 

The above assessment methods only evaluate whether the stability conditions are satisfied and do not provide any control actions to stabilize the system when they are violated. Passivity-based methods can also be used to enforce stability. Existing methods improve the passivity of GFM IBRs and thereby enhance stability by introducing virtual impedance or low-frequency active damping loops \cite{passivity_activeDamping}, or redesigning the internal controller \cite{passivity_controlRedesign}. However, these methods require detailed knowledge of the IBR control architecture and parameters, as well as access to modify the internal controllers. This limits their practicality because IBR controller designs are typically proprietary, and manufacturers may need to be involved for any modifications \cite{SEI_paper}. 

To address these limitations, this paper introduces a non-intrusive approach to enforce stability of transmission systems. This approach does not require reprogramming the IBR controllers or detailed knowledge of the IBR proprietary control architectures and parameters. Instead, it is based on output-feedback passivity theory and uses the $\mathcal{L}_2$ gain of the IBR along with its terminal current and voltage measurements. The proposed Stability Enforcement Interface (SEI) can stabilize an unstable transmission system by passivating the IBR dynamics seen by its host grid. Compared with our previous work \cite{SEI_paper} that aims to enforce the stability of IBR-dominated microgrids, this paper extends SEI's application to bulk transmission systems with a mix of SGs and IBRs.

The rest of the paper is organized as follows. Section \ref{sec:prob} describes the local stability enforcement criterion, Section \ref{sec:method} discusses the SEI architecture and control design, Section \ref{sec:sim} evaluates the effectiveness of the SEI when integrated into a GFM IBR in the modified IEEE 39-bus system, and Section \ref{sec:concl} summarizes the paper and describes future work.

\section{Local Stability Enforcement Criterion}
\label{sec:prob}

%This paper considers a transmission system with a mix of SGs and GFM IBRs. These units are connected at different buses through a transmission network comprising transmission lines, transformers, and loads. 
% One GFM IBR is designated as the \emph{target GFM IBR}, which refers to the particular unit selected for SEI installation. All the other components in the system, including SGs, remaining GFM IBRs, and the transmission network, are collectively referred to as the \emph{external transmission system}. 
%Although individual GFM IBRs may operate stably in islanded or local operation, integrating them into the transmission system can introduce adverse interactions at both device and network levels, leading to undesired operating conditions that compromise system stability and performance. Therefore, the objective of this study is to enhance the stability of GFM IBRs connected to the transmission system using a non-intrusive SEI that enforces the desired passivity condition without modifying the IBR internal controller. %One GFM IBR is identified as the \emph{target GFM IBR}, representing the unit selected to evaluate the performance of the SEI.

% To formulate the stability enforcement problem, the dynamics of GFM IBRs, and the transmission network are described using state space models.

% \subsection{Dynamics of GFM IBRs}

The small-signal dynamics of a GFM IBR is described as
\begin{subequations}\label{eq:IBR_ss}
\begin{align}
    \Delta\dot{\mathbf{x}}_{\mathrm{IBR}}
    &= A_{\mathrm{IBR}}\Delta\mathbf{x}_{\mathrm{IBR}}
    + B_{\mathrm{IBR}}\Delta\mathbf{i}_{\mathrm{odq}}^\mathrm{IBR}
    \label{eq:IBR_ss1} \\[2pt]
    \Delta\mathbf{v}_{\mathrm{odq}}^\mathrm{IBR}
    &= C_{\mathrm{IBR}}\Delta\mathbf{x}_{\mathrm{IBR}}.
    \label{eq:IBR_ss2}
\end{align}
\end{subequations}
Here, $\Delta$ represents the deviations of the variables from their steady-state values. The state vector $\mathbf{x}_{\mathrm{IBR}}$ contains the integrator states of the IBR current and voltage controllers and the LC filter states, namely inverter-side current and output capacitor voltage, expressed in the direct-quadrature (d-q) reference frame. The input and output vectors of the state space representation are the terminal current and terminal voltage of the IBR in the d-q reference frame, $\mathbf{i}_{\mathrm{odq}}^\mathrm{IBR}$ and $\mathbf{v}_{\mathrm{odq}}^\mathrm{IBR}$, respectively. The matrices $A_{\mathrm{IBR}}$, $B_{\mathrm{IBR}}$, and $C_{\mathrm{IBR}}$ can be derived using the IBR dynamics presented in \cite{Imasha_MG}.

GFM IBRs are designed and tuned at the device level under predefined grid conditions. When they are integrated into actual power grids, they may interact adversely with the host system because IBR manufacturers may not know the exact host-system dynamics beforehand. These interactions can affect stability not only at the device level but also at the system level. Grid operators and IBR owners may not have authorized access to modify the proprietary parameters of the IBR internal controller in order to retune and stabilize the system. Therefore, for non-manufacturer parties, the key question is 
\emph{how to ensure the stable integration of IBRs into the host transmission system without reprogramming IBR controllers or communicating with the rest of the transmission system.}

Assuming that all the eigenvalues of  $A_{\mathrm{IBR}}$ lie in the open left half-plane of the complex plane \cite{Khalil_NonlinearControl}, the IBR's terminal current-to-voltage mapping $\mathcal{F}_{\mathrm{IBR}}$: $\Delta\mathbf{i}_{\mathrm{odq}}^\mathrm{IBR}$ $\rightarrow$  $\Delta\mathbf{v}_{\mathrm{odq}}^\mathrm{IBR}$ has a finite $\mathcal{L}_2$ gain $\gamma>0$ satisfying

\begin{equation}
\int_{0}^{t}
\left[\Delta \mathbf{v}_{\mathrm{odq}}^\mathrm{IBR}\right]^{\top}
\Delta \mathbf{v}_{\mathrm{odq}}^\mathrm{IBR}\, d\tau 
\leq \gamma^{2}
\int_{0}^{t}
\left[\Delta \mathbf{i}_{\mathrm{odq}}^\mathrm{IBR}\right]^{\top}
\Delta \mathbf{i}_{\mathrm{odq}}^\mathrm{IBR}\, d\tau
\label{eq:L2_gain}
\end{equation}
for all square-integrable inputs, in this case terminal current deviations ($\Delta \mathbf{i}_{\mathrm{odq}}^\mathrm{IBR}$), and with zero initial conditions \cite{Hill_Moylan}. 

As shown in \autoref{fig:SEI_architecture}, the proposed SEI is connected between the IBR introducing instability \footnote{It can be challenging to identify the root cause of instability \cite{TH_oscillation}. This paper assumes the IBR causing instability is known. Identifying the root cause of instability or oscillations is out of the scope of this paper.} and its host transmission system.
The combined IBR-SEI system can be described by the terminal mapping $\mathcal{F}_{\mathrm{IBR+SEI}}:
    \Delta\mathbf{i}_{\mathrm{odq}}^{\mathrm{pcc}}
    \longmapsto
    \Delta\mathbf{v}_{\mathrm{odq}}^{\mathrm{pcc}}$
where $\Delta\mathbf{i}_{\mathrm{odq}}^{\mathrm{pcc}}$ and $\Delta\mathbf{v}_{\mathrm{odq}}^{\mathrm{pcc}}$ denote the current and voltage deviations at the point of common coupling (PCC) between the combined IBR-SEI and the transmission system.

Following the device-level stability condition in \cite{SEI_paper}, our objective is to make the terminal current-to-voltage mapping of the combined IBR-SEI system output-feedback passive (OFP). Based on the OFP definition in \cite{Hill_Moylan}, there is a passivity index $\sigma>0$ such that
\begin{equation}
\int_{0}^{t}
\left[\Delta\mathbf{i}_{\mathrm{odq}}^{\mathrm{pcc}}\right]^{\mathsf{T}}
\Delta\mathbf{v}_{\mathrm{odq}}^{\mathrm{pcc}}
\,\mathrm{d}\tau
-\sigma
\int_{0}^{t}
\left[\Delta\mathbf{v}_{\mathrm{odq}}^{\mathrm{pcc}}\right]^{\mathsf{T}}
\Delta\mathbf{v}_{\mathrm{odq}}^{\mathrm{pcc}}
\,\mathrm{d}\tau
\geq 0
\label{eq:IBR_SEI_OFP}
\end{equation}
for all square-integrable inputs, in this case terminal current deviations ($\Delta\mathbf{i}_{\mathrm{odq}}^{\mathrm{pcc}}$), and with zero initial conditions.

Therefore, the non-intrusive stability enforcement problem is formulated as a decentralized passivation problem. The $\mathcal{L}_2$ gain of the IBR and its terminal current and voltage measurements are used to design the SEI such that the combined IBR-SEI mapping satisfies \eqref{eq:IBR_SEI_OFP} without modifying the IBR internal controller or communicating with the rest of the transmission system. The SEI structure, control laws, and parameter selection conditions are discussed in Section \ref{sec:method}. %Since the OFP for the transmission system with SGs and transmission lines is not established, \eqref{eq:IBR_SEI_OFP} cannot guarantee complete system stability. Therefore, the effectiveness of the SEI in enforcing system-level stability is evaluated using detailed EMT simulations as described in Section \ref{sec:sim}.

\section{Stability Enforcement Interface Architecture and Control Design}
\label{sec:method}

\begin{figure}[htbp]
    \centering
    \includegraphics[width=\linewidth]{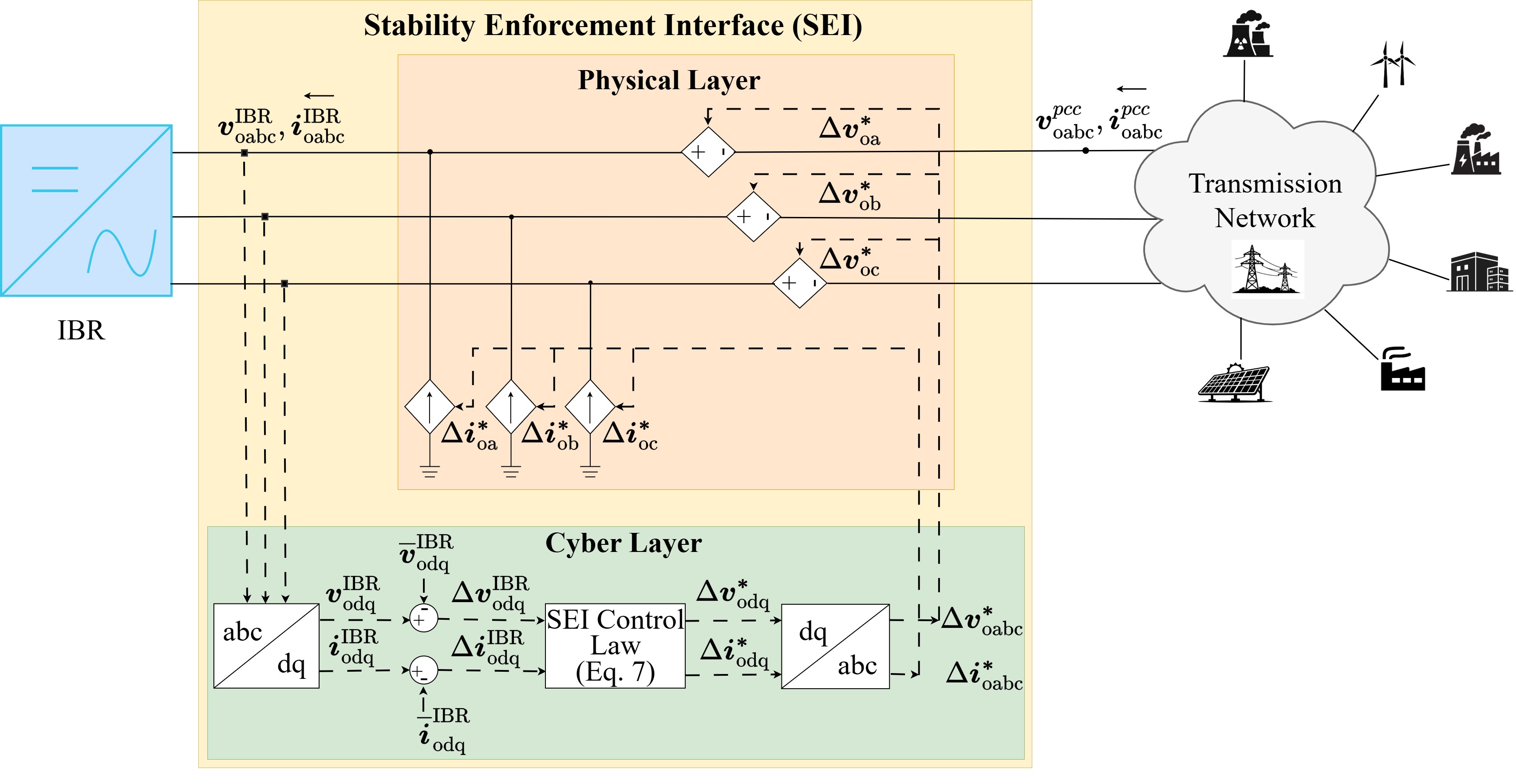}
    \caption{Cyber-physical architecture of the SEI interfacing the IBR with the transmission network.}
    \label{fig:SEI_architecture}
\end{figure}

The proposed non-intrusive SEI for transmission systems has the cyber-physical architecture shown in \autoref{fig:SEI_architecture} and is connected between an IBR and its host transmission system. The physical layer of the SEI consists of ideal three-phase controlled voltage and current sources connected in series and parallel, respectively, at the PCC. The cyber layer consists of the controller, which generates reference signals for the controlled sources based on IBR terminal current and voltage measurements. Therefore, the SEI requires no modifications to the IBR's internal controller.

\subsection{SEI control law}

The measured three-phase terminal voltages and currents of the IBR are transformed into the d-q reference frame, and their deviations from the corresponding steady-state values are calculated as
\begin{equation}
\Delta\mathbf{v}_{\mathrm{odq}}^{\mathrm{IBR}}
=
\mathbf{v}_{\mathrm{odq}}^{\mathrm{IBR}}
-
\overline{\mathbf{v}}_{\mathrm{odq}}^{\mathrm{IBR}},
\qquad
\Delta\mathbf{i}_{\mathrm{odq}}^{\mathrm{IBR}}
=
\mathbf{i}_{\mathrm{odq}}^{\mathrm{IBR}}
-
\overline{\mathbf{i}}_{\mathrm{odq}}^{\mathrm{IBR}}
\label{eq:terminal_deviations}
\end{equation}
where $\overline{\mathbf{v}}_{\mathrm{odq}}^\mathrm{IBR}$ and $\overline{\mathbf{i}}_{\mathrm{odq}}^\mathrm{IBR}$ are the steady-state terminal voltage and current in the d-q reference frame, respectively. The voltages and currents of the SEI interconnection shown in \autoref{fig:SEI_architecture} satisfy the following relationships in the d-q reference frame:
\begin{equation}
\Delta\mathbf{v}_{\mathrm{odq}}^{\mathrm{pcc}}
=
\Delta\mathbf{v}_{\mathrm{odq}}^{\mathrm{IBR}}
-
\Delta\mathbf{v}_{\mathrm{odq}}^{\star},
\qquad
\Delta\mathbf{i}_{\mathrm{odq}}^{\mathrm{pcc}}
=
\Delta\mathbf{i}_{\mathrm{odq}}^{\mathrm{IBR}}
-
\Delta\mathbf{i}_{\mathrm{odq}}^{\star}
\label{eq:SEI_terminal_relations}
\end{equation}
where $\Delta\mathbf{v}_{\mathrm{odq}}^{\star}$ and $\Delta\mathbf{i}_{\mathrm{odq}}^{\star}$ are the reference signals of the controlled voltage and current sources, respectively. The following control law is used to passivate the IBR's terminal dynamics:
\begin{subequations}
\label{eq:SEI_transformation}
\begin{align}
    \Delta\mathbf{v}_{\mathrm{odq}}^{\mathrm{pcc}}
    &=
    \mu\Delta\mathbf{i}_{\mathrm{odq}}^\mathrm{IBR}
    +
    \eta\Delta\mathbf{v}_{\mathrm{odq}}^\mathrm{IBR}    
    \label{eq:SEI_voltage_transformation}\\
    \Delta\mathbf{i}_{\mathrm{odq}}^{\mathrm{pcc}}
    &=
    \Delta\mathbf{i}_{\mathrm{odq}}^\mathrm{IBR}
    +
    \lambda\Delta\mathbf{v}_{\mathrm{odq}}^\mathrm{IBR}
    \label{eq:SEI_current_transformation}
\end{align}
\end{subequations}
where $\lambda$, $\mu$, and $\eta$ are the SEI parameters \cite{sei_parameter_ref,SEI_paper}. The reference signals for the controlled voltage and current sources are calculated by combining \eqref{eq:SEI_terminal_relations} and \eqref{eq:SEI_transformation} as shown in \eqref{eq:SEI_control_law}.
\begin{subequations}
\label{eq:SEI_control_law}
\begin{align}
    \Delta\mathbf{v}_{\mathrm{odq}}^{\star}
    &=
    (1-\eta)\Delta\mathbf{v}_{\mathrm{odq}}^\mathrm{IBR}
    -
    \mu\Delta\mathbf{i}_{\mathrm{odq}}^\mathrm{IBR}
    \label{eq:SEI_voltage_control}\\
    \Delta\mathbf{i}_{\mathrm{odq}}^{\star}
    &=
    -\lambda\Delta\mathbf{v}_{\mathrm{odq}}^\mathrm{IBR}
    \label{eq:SEI_current_control}
\end{align}
\end{subequations}
These reference signals in the d-q reference frame are transformed back into three-phase signals and fed into the controlled sources as shown in \autoref{fig:SEI_architecture}. 

\subsection{SEI parameter selection}

The SEI parameters are selected based on the $\mathcal{L}_2$ gain $\gamma$ of the mapping $\mathcal{F}_{\mathrm{IBR}}$: $\mathbf{i}_{\mathrm{odq}}^\mathrm{IBR}$ $\rightarrow$  $\mathbf{v}_{\mathrm{odq}}^\mathrm{IBR}$ of the IBR. $\mathcal{L}_2$ gain of the IBR can be calculated using the data-driven $\mathcal{L}_2$ gain estimation method proposed by \cite{L2gain_beqa}. With the control law \eqref{eq:SEI_control_law}, the combined mapping of the IBR-SEI, $\mathcal{F}_{\mathrm{IBR+SEI}}:
    \Delta\mathbf{i}_{\mathrm{odq}}^{\mathrm{pcc}}
    \longmapsto
    \Delta\mathbf{v}_{\mathrm{odq}}^{\mathrm{pcc}}$, as described in \eqref{eq:SEI_transformation} will be OFP with passivity index
\begin{equation}
\sigma
=
\frac{1}{2}
\left(
\frac{1}{\mu}
+
\frac{\lambda}{\eta}
\right)
>0
\label{eq:sei_ofp_index}
\end{equation}
if the parameters satisfy the following conditions \cite{sei_parameter_ref}:
\begin{equation}
0 < \eta\gamma \le \mu,
\qquad
 0 < \lambda\mu < \eta. 
\label{eq:sei_parameter_conditions}
\end{equation}

% The SEI parameters used in this study are provided in Section \ref{subsec: sys res sei}.

\section{Case Study}
\label{sec:sim}

%This section presents the test transmission system configuration and a motivating case, and it shows the effectiveness of the SEI.

\subsection{Test transmission system configuration}

\begin{figure}[htbp]
    \centering
    \includegraphics[width=\linewidth]{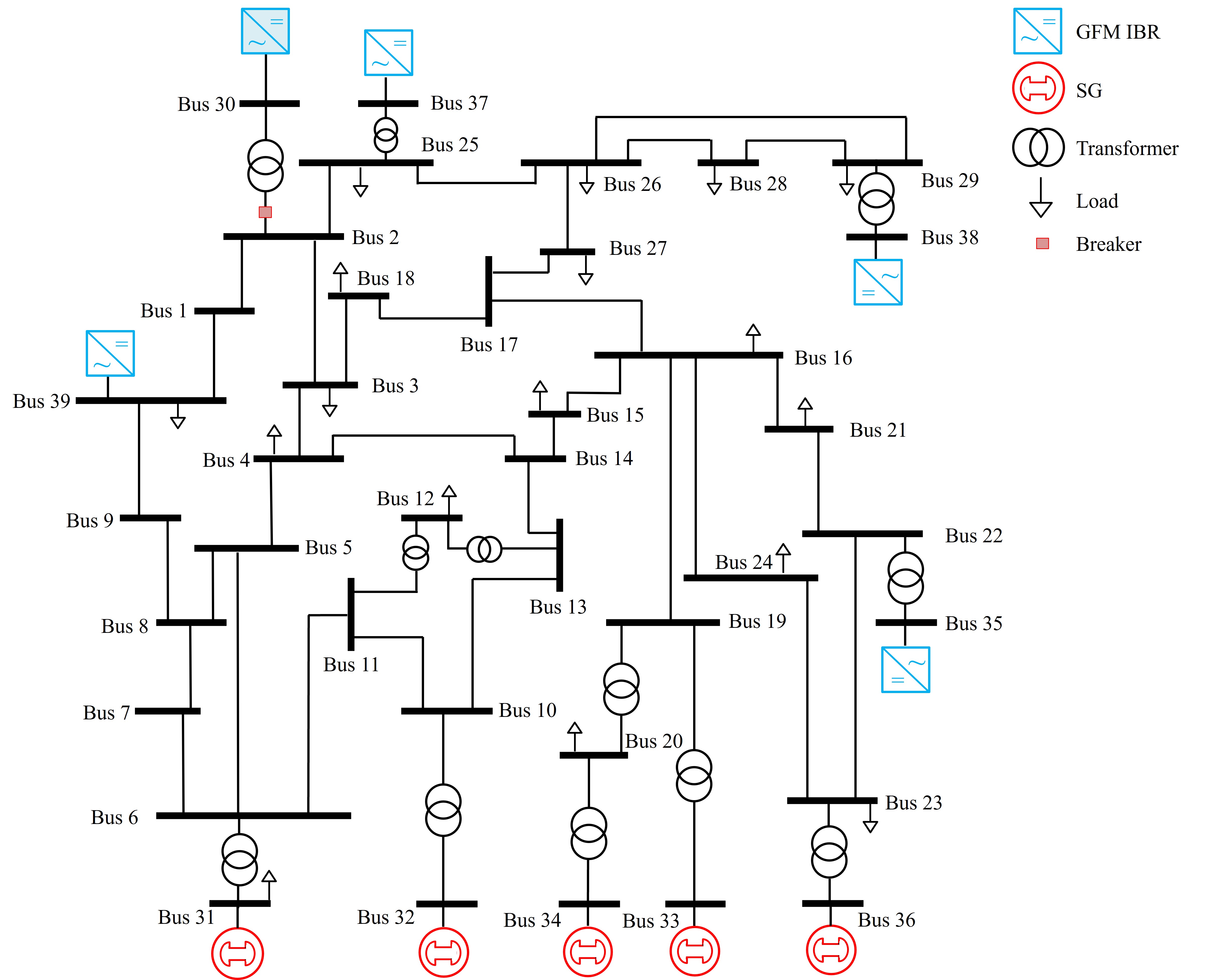}
    \caption{Modified IEEE 39-bus test system.}
    \label{fig:39bus}
\end{figure}

The test system in \autoref{fig:39bus} is adapted from the open-source IEEE 39-bus system in \cite{NRELpscad_39}. It consists of five GFM IBRs connected at buses 30, 35, 37, 38, and 39, and five SGs connected at buses 31, 32, 33, 34, and 36. Each SG is represented by a detailed synchronous machine model that captures the stator and rotor electromagnetic transients and the rotor electromechanical dynamics. The machines include AC7B excitation systems and GAST turbine-governor models \cite{NREL_paper}. The SG models and their control parameters remain the same as in the original 39-bus system, except that secondary frequency regulation through automatic generation control is not considered. The transmission lines, transformers, and constant-$PQ$ loads in the original model remain unchanged. 

The GFM IBRs at buses 35, 37, 38, and 39 remain consistent with those in the original 39-bus system, and \cite{NREL_paper} describes their detailed implementation. The GFM IBR at Bus 30 is modeled using an average-model inverter with an LC output filter. It has a real power rating of $250~\mathrm{MW}$, a rated line-to-line voltage of $18~\mathrm{kV}$, and a rated RMS current of $8.45~\mathrm{kA}$. Its control architecture includes droop, voltage, and current controllers as presented in \cite{Imasha_MG}. The test system is implemented in PSCAD, and the simulations use a time step of $5~\mu\mathrm{s}$.

\subsection{A motivating example}
\label{subsec:motivating case}

Initially, the IBR at Bus 30 operates in islanded mode, powering a local load of $9~\mathrm{MW}$, while the other generating units remain connected to the transmission system and supply the original loads of the 39-bus system. A synchronization mechanism is introduced before closing the interconnection breaker to ensure that the IBR and grid voltages satisfy the specified tolerances for frequency, voltage magnitude, and phase angle as given by 
$\left|f_{\mathrm{IBR}}-f_{\mathrm{grid}}\right|
\leq 0.1~\mathrm{Hz},\
\frac{\left|V_{\mathrm{IBR}}-V_{\mathrm{grid}}\right|}
     {V_{\mathrm{grid}}}
\leq 0.02, \
\left|\theta_{\mathrm{IBR}}-\theta_{\mathrm{grid}}\right|
\leq 5^\circ.$
This process prevents large, undesired transient currents that could result from closing the breaker under mismatched IBR and grid voltage conditions.

\begin{figure}[htbp]
    \centering

    \subfloat[]{
        \includegraphics[
            width=0.47\columnwidth,
            height=0.35\linewidth
        ]{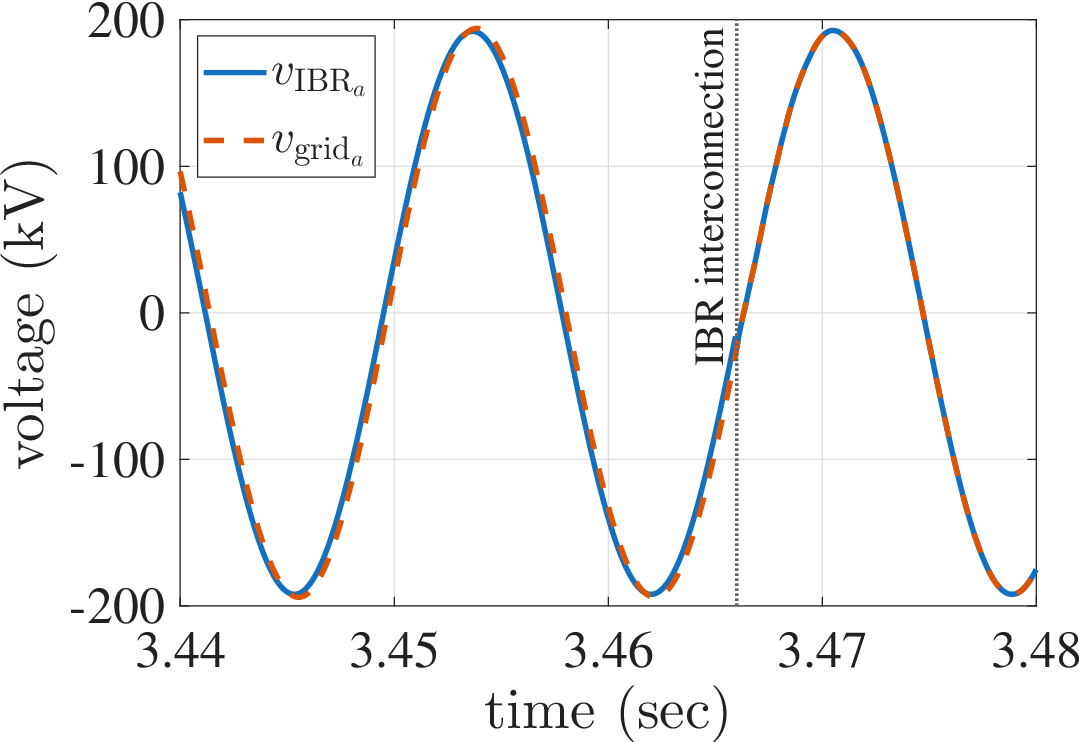}
        \label{fig:synca}
    }
    \hfill
    \subfloat[]{
        \includegraphics[
            width=0.47\columnwidth, 
            height=0.35\linewidth
        ]{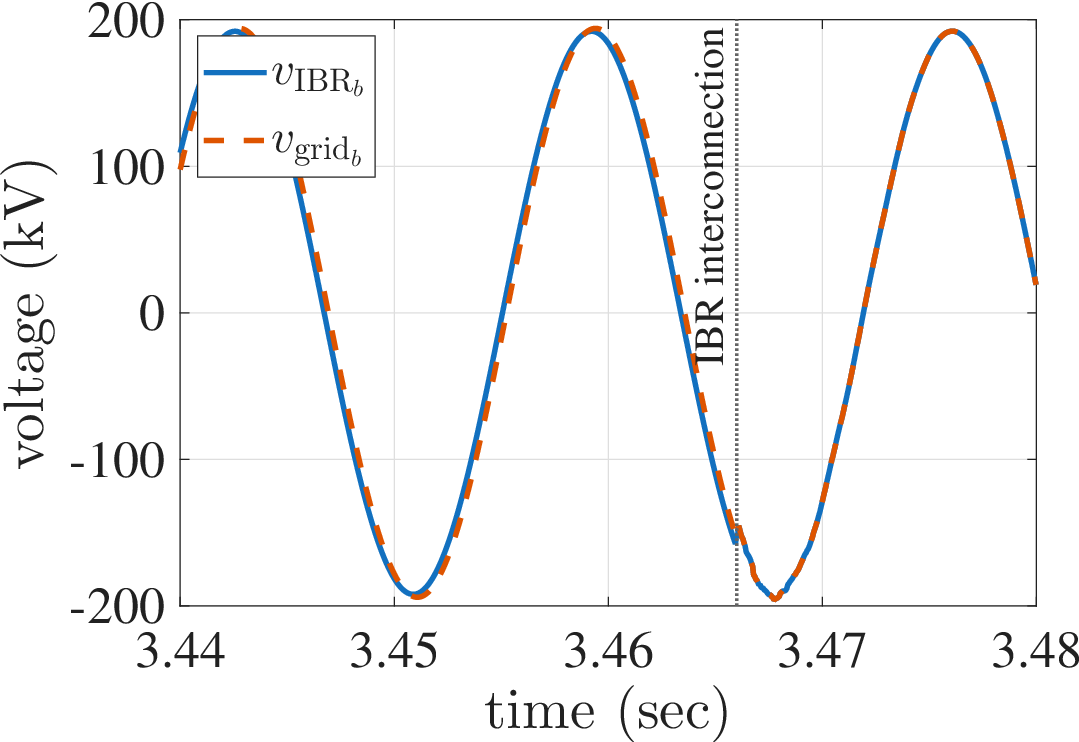}
        \label{fig:syncb}
    }

    \caption{Voltage waveforms on the IBR side and grid side (Bus 2) of the interconnection breaker during synchronization:
    (a) phase $a$; (b) phase $b$.}
    \label{fig:sync_voltages}
\end{figure}

\begin{figure}[htbp]
    \centering

    \subfloat[]{
        \includegraphics[
            width=0.47\columnwidth,
            height=0.35\linewidth
        ]{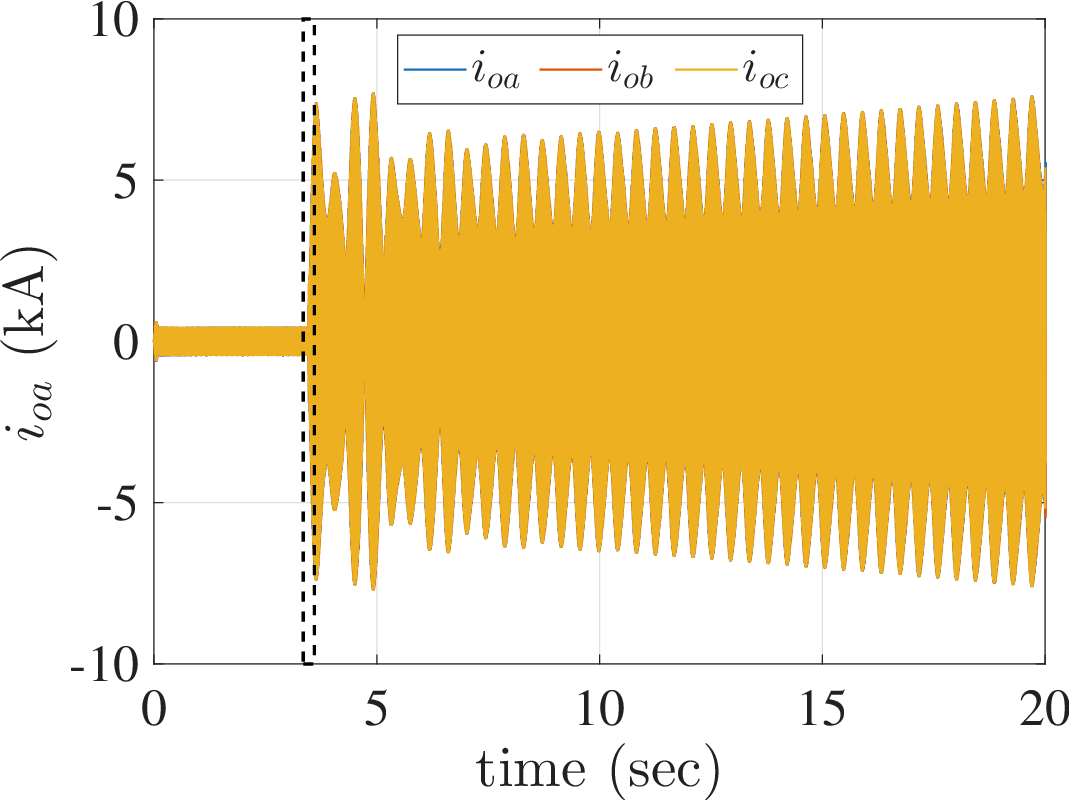}
        \label{fig:Io_motivating_case}
    }
    \hfill
    \subfloat[]{
        \includegraphics[
            width=0.47\columnwidth,
            height=0.35\linewidth
        ]{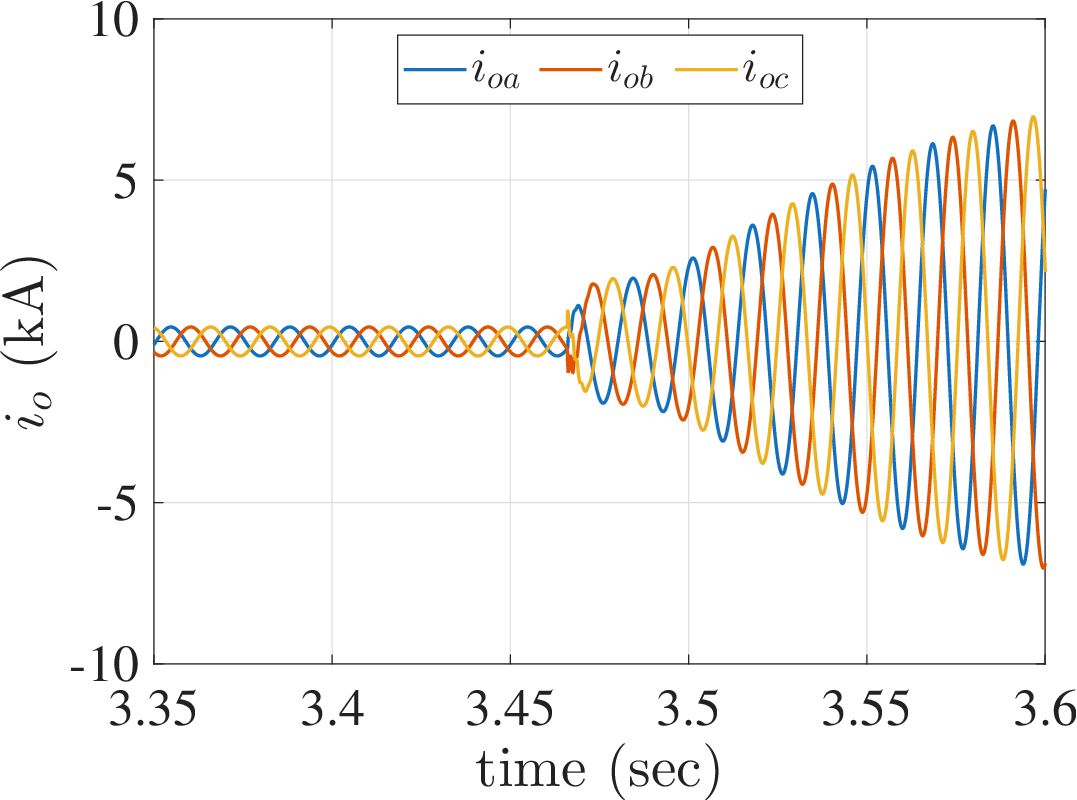}
        \label{fig:Io_motivating_case_zoomed}
    }

    \caption{Output current of the IBR at Bus 30 in the motivating case:
    (a) full response; (b) zoomed-in view.}
    \label{fig:Io_motivating_combined}
\end{figure}

\begin{figure}[htbp]
    \centering

    \subfloat[]{
        \includegraphics[width=0.47\linewidth, height=0.35\linewidth]{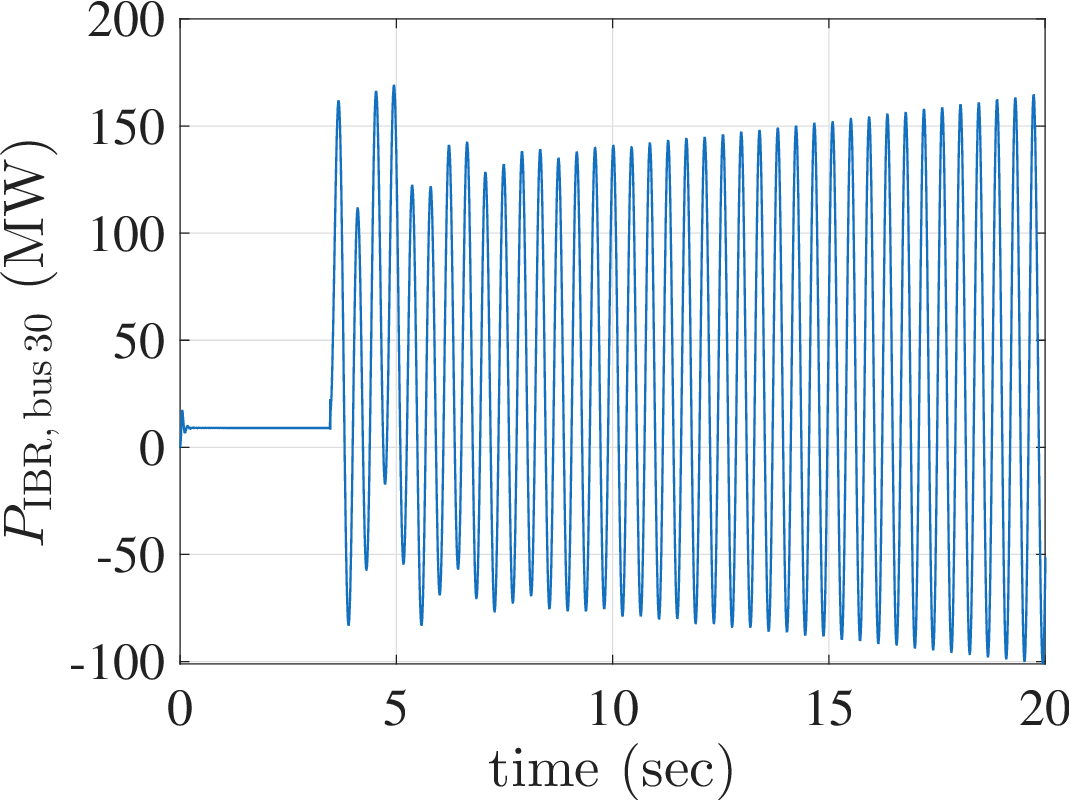}
        \label{fig:Pout_IBR_motivating_case}
    }
    \hfill
    \subfloat[]{
        \includegraphics[width=0.47\linewidth, height=0.35\linewidth]{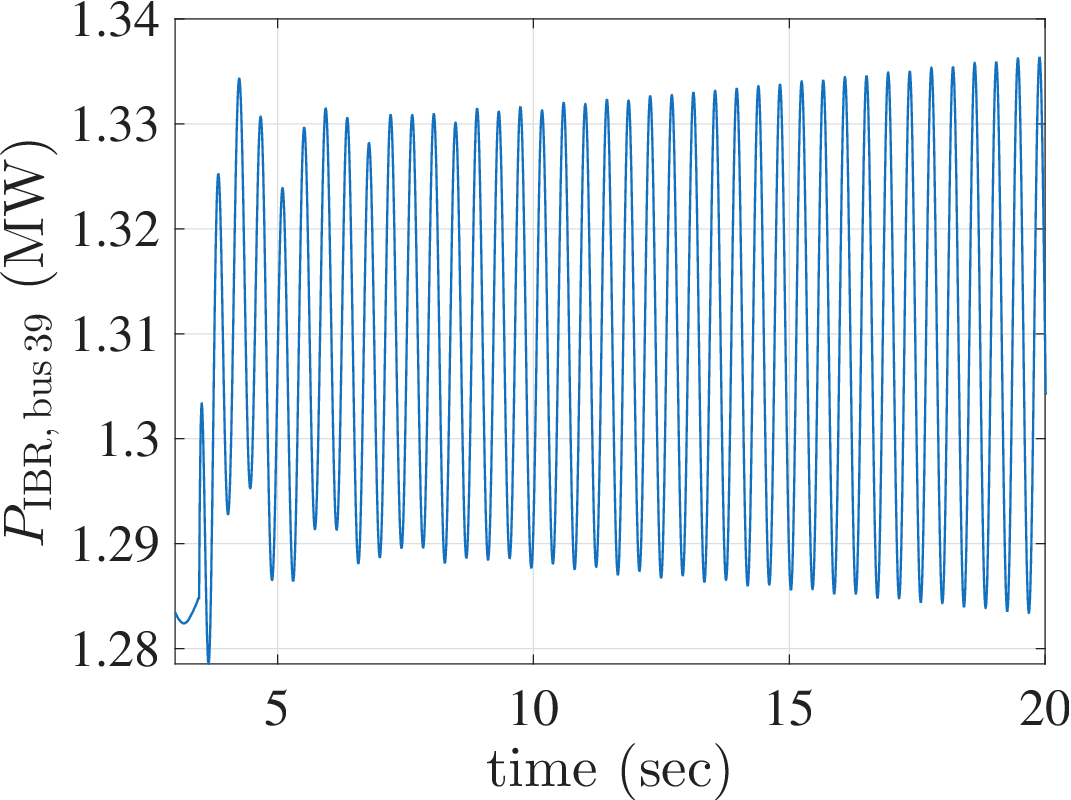}
        \label{fig:Pout_IBR39_motivating_case}
    }

    \caption{Real power responses of the IBRs in the motivating case: (a) IBR at Bus 30; (b) IBR at Bus 39, showing the propagation of the oscillatory response through the transmission network.}
    \label{fig:Pout_IBR_motivating_combined}
\end{figure}

At $t=3.466~\mathrm{s}$, the IBR at Bus 30 is connected to the transmission system after proper synchronization, as shown in \autoref{fig:sync_voltages}. Additional loads of $50~\mathrm{MW}$ and $100~\mathrm{MW}$ are connected at buses 30 and 25, respectively, $50~\mathrm{ms}$ after closing the breaker. 
%This additional loading shifts the operating point of the system such that the target IBR injects real power into the transmission system. 
As shown in Fig.~\ref{fig:Io_motivating_combined}\subref{fig:Io_motivating_case}, the output current of the IBR at Bus 30 develops growing oscillations after interconnection with the transmission system. 
%It is important to note that growing oscillations also appear even without the additional loads connected to the system. Therefore, the additional loads only modify the power flow operating point and are not the cause of the observed instability. 
The zoomed-in figure of the output current in Fig.~\ref{fig:Io_motivating_combined}\subref{fig:Io_motivating_case_zoomed} shows that the IBR has a stable operation before breaker closure. The observed unstable oscillatory behavior arises from the dynamic interaction between the IBR and the interconnected transmission system, rather than from an unstable islanded operation or improper time of closing the breaker. Fig.~\ref{fig:Pout_IBR_motivating_combined}\subref{fig:Pout_IBR_motivating_case} shows the oscillatory real power response of the IBR at Bus 30. The real power response of the IBR at Bus 39  in Fig.~\ref{fig:Pout_IBR_motivating_combined}\subref{fig:Pout_IBR39_motivating_case} indicates that these oscillations propagate through the transmission network. These two IBRs are modeled with different control structures and therefore have distinct real power responses. The response at Bus 39 is only considered here to show how the growing oscillations at the IBR at Bus 30 propagate to the neighboring devices after its interconnection. Thus, this motivating example captures both the local response of the IBR at Bus 30 and the propagation of its oscillations through the transmission network. 

Before integrating the IBR at Bus 30, the host transmission system is stable. Therefore, it is natural to suspect the IBR at Bus 30 is the root cause of the growing oscillations. Next, we enable the SEI installed between the IBR at Bus 30 and the host transmission system and evaluate its performance.

%This IBR interconnection scenario is used as the motivating case in this study to evaluate the performance of the SEI. 

% \begin{figure}[htbp]
%     \centering
%     \includegraphics[width=0.8\linewidth]{Figures/Io_motivating_case.eps}
%     \caption{Output current of the target IBR in the motivating case.}
%     \label{fig:Io_motivating_case}
% \end{figure}

% \begin{figure}[htbp]
%     \centering
%     \includegraphics[width=0.8\linewidth]{Figures/Io_motivating_case_zoomed.eps}
%     \caption{Zoomed-in view of the output current of the target IBR in the motivating case.}
%     \label{fig:Io_motivating_case_zoomed}
% \end{figure}

\subsection{System response with the SEI}
\label{subsec: sys res sei}

The SEI is installed at the terminals of the IBR at Bus 30, as shown in \autoref{fig:SEI_architecture}. All other system settings remain the same as in Section \ref{subsec:motivating case}. The IBR at Bus 30 has a finite $\mathcal{L}_2$ gain $\gamma=13.696$. The SEI parameters are: $\lambda=0.049$, $\mu=4.9$, $\eta=0.25$, and $\sigma=0.2$. 

\begin{figure}[htbp]
    \centering
    \subfloat[]{
        \includegraphics[width=0.47\linewidth, height=0.35\linewidth]{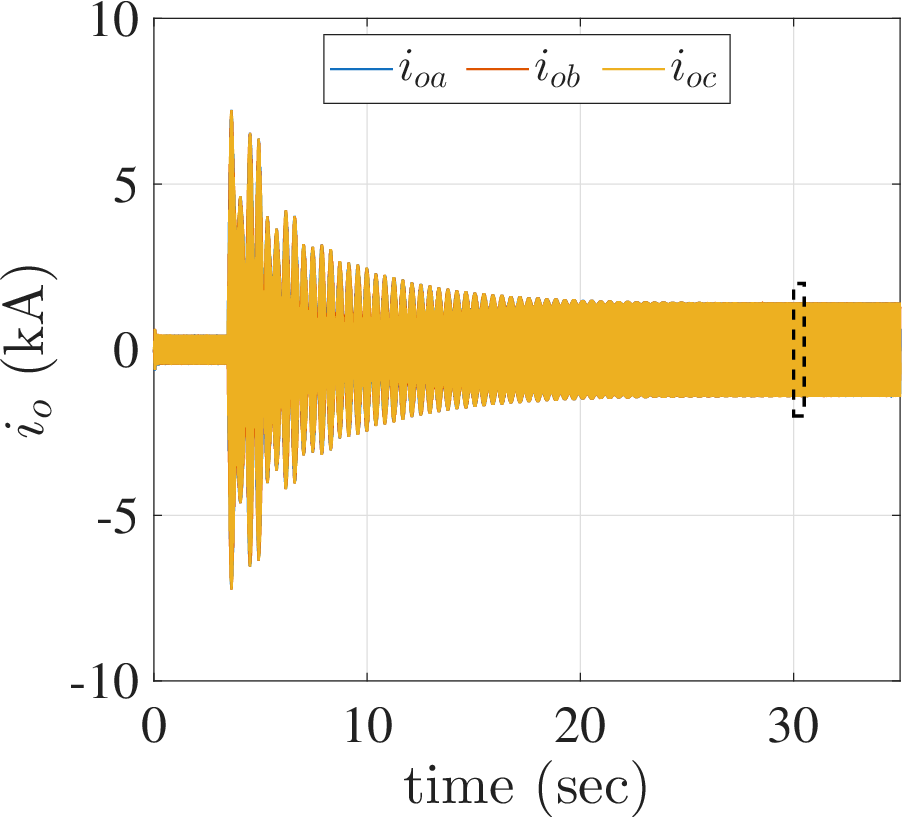}
        \label{fig:Io_sei}
    }
    \hfill%
    \subfloat[]{
        \includegraphics[width=0.47\linewidth, height=0.35\linewidth]{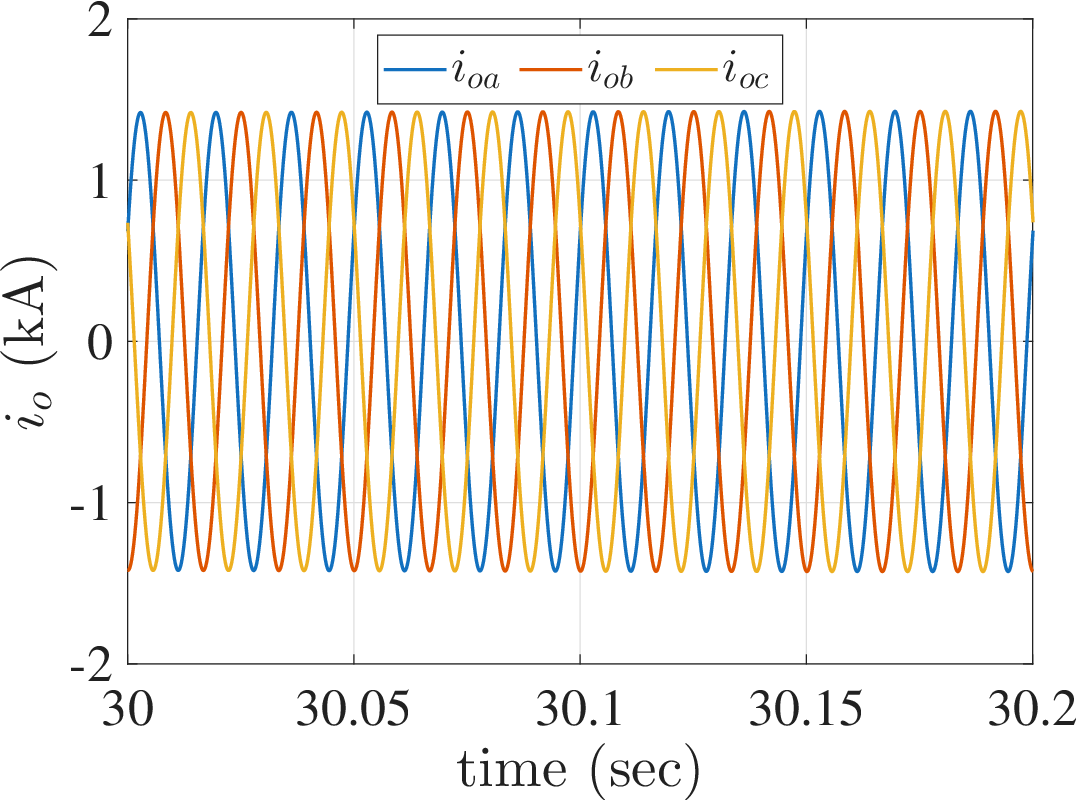}
        \label{fig:Io_sei_zoomed}
    }

    \caption{Output current of IBR at Bus 30 when the SEI is introduced: (a) full response; (b) zoomed-in view during steady-state.}
    \label{fig:Io_sei_combined}
\end{figure}

\begin{figure}[htbp]
    \centering

    \subfloat[]{
        \includegraphics[width=0.47\linewidth, height=0.35\linewidth]{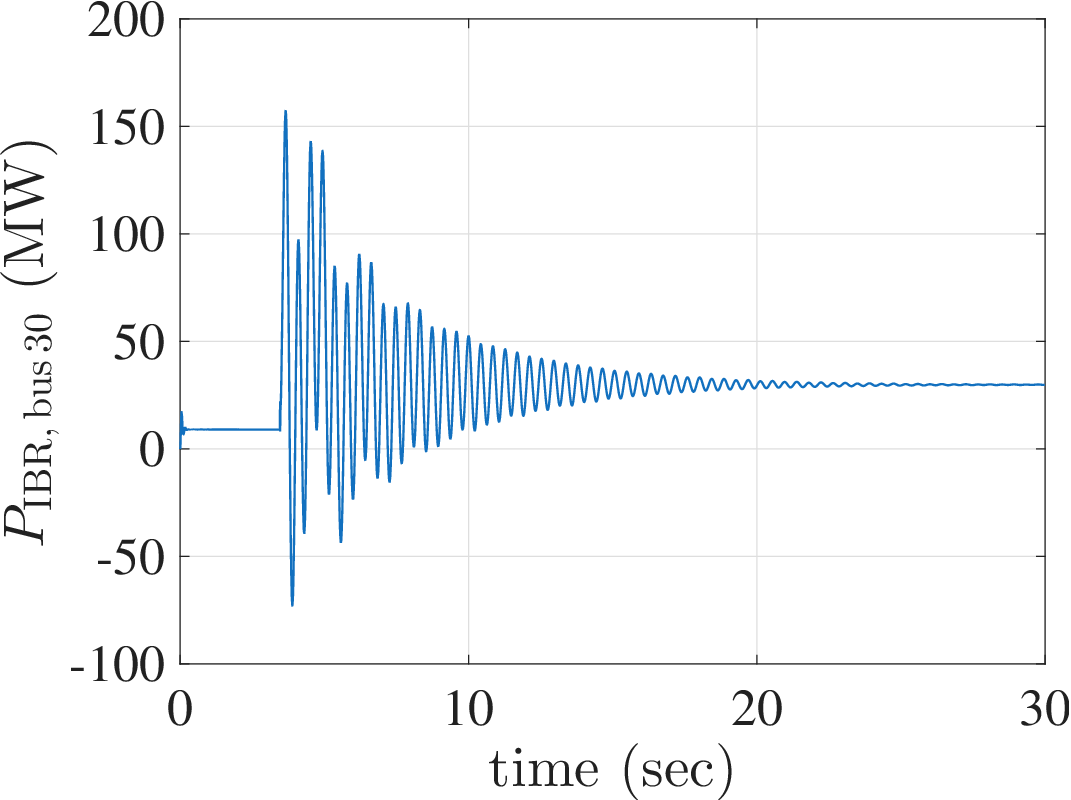}
        \label{fig:Pout_IBR30_sei}
    }
    \hfill
    \subfloat[]{
        \includegraphics[width=0.47\linewidth, height=0.35\linewidth]{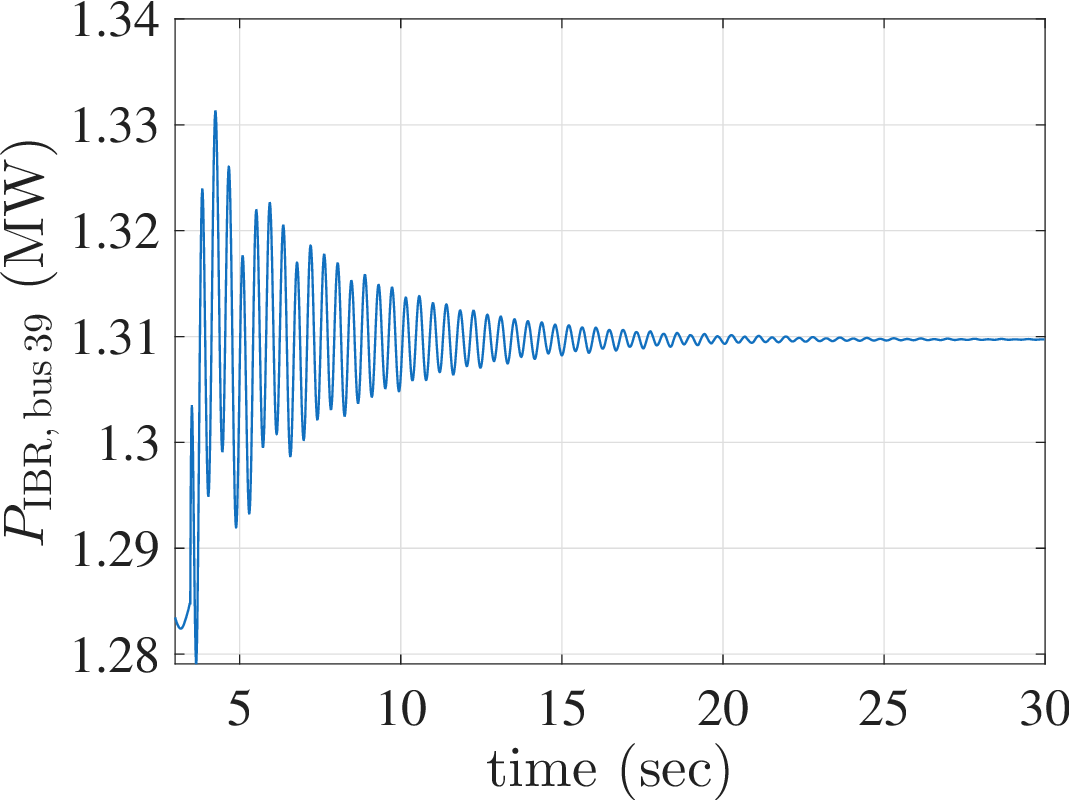}
        \label{fig:Pout_IBR39_sei}
    }

    \caption{Real power responses after introducing the SEI: (a) IBR at Bus 30; (b) IBR at Bus 39.}
    \label{fig:Pout_IBR39_30_sei_combined}
\end{figure}

Fig.~\ref{fig:Io_sei_combined}\subref{fig:Io_sei} shows how the IBR output current oscillations decay after the interconnection, unlike the growing oscillations observed when no SEI was in place. The zoomed-in output current waveform in Fig.~\ref{fig:Io_sei_combined}\subref{fig:Io_sei_zoomed} shows the three-phase currents converging to balanced sinusoidal waveforms. 
% \textcolor{red}{The corresponding d-q components of the output current are shown in \autoref{fig:Iodq_sei} and they converge to their steady-state values.}
Fig.~\ref{fig:Pout_IBR39_30_sei_combined}\subref{fig:Pout_IBR30_sei} shows the real power response of the IBR at Bus 30 when the SEI is introduced. After the initial transients decay, the IBR maintains a real power injection of $30~\mathrm{MW}$ into the transmission network. The real power response of the IBR at Bus 39 in Fig.~\ref{fig:Pout_IBR39_30_sei_combined}\subref{fig:Pout_IBR39_sei} shows that the propagated growing oscillations are suppressed after the SEI is introduced at Bus 30. These results demonstrate that the SEI at the device level successfully stabilizes the unstable IEEE 39-bus system shown in Section \ref{subsec:motivating case} without reprogramming the IBR or communicating with its host grid.

% \begin{figure}[htbp]
%     \centering
%     \includegraphics[width=0.7\linewidth]{Figures/Pout_IBR30_sei.eps}
%     \caption{Real power response of the target IBR at bus 30 when the SEI is introduced.}
%     \label{fig:Pout_IBR30_sei}
% \end{figure}

% \begin{figure}[htbp]
%     \centering
%     \includegraphics[width=0.7\linewidth]{Figures/Pout_IBR39_sei.eps}
%     \caption{Real power response of the GFM IBR at bus 39 after introducing the SEI at the target IBR at bus 30.}
%     \label{fig:Pout_IBR39_sei}
% \end{figure}

%------------------------------------------

% \begin{figure}[htbp]
%     \centering

%     \subfloat[]{
%         \includegraphics[
%             width=0.472\linewidth,
%             height=0.45\linewidth
%         ]{Figures/Iod_sei.eps}
%         \label{fig:Iod_sei}
%     }
%     \hfill%
%     \subfloat[]{
%         \includegraphics[
%             width=0.472\linewidth,
%             height=0.45\linewidth
%         ]{Figures/Ioq_sei.eps}
%         \label{fig:Ioq_sei}
%     }

%     \caption{$dq$-components of the target IBR output current when the SEI is introduced: (a) $d$-component; (b) $q$-component.}
%     \label{fig:Iodq_sei}
% \end{figure}

% \begin{figure}[htbp]
%     \centering
%     \includegraphics[width=\linewidth]{Figures/Pout_IBR_sei.eps}
%     \caption{Real power output of the target IBR with the SEI.}
%     \label{fig:Pout_IBR_sei}
% \end{figure}

% \begin{figure}[htbp]
%     \centering
%     \includegraphics[width=\linewidth]{Figures/Iod_sei.eps}
%     \caption{$d$-component of the output current of the target IBR when the SEI is introduced.}
%     \label{fig:Iod_sei}
% \end{figure}

% \begin{figure}[htbp]
%     \centering
%     \includegraphics[width=\linewidth]{Figures/Ioq_sei.eps}
%     \caption{$q$-component of the output current of the target IBR when the SEI is introduced.}
%     \label{fig:Ioq_sei}
% \end{figure}

\subsection{SEI energy requirement}

\begin{figure}[htbp]
    \centering

    \subfloat[]{
        \includegraphics[width=0.47\columnwidth, height=0.35\linewidth]{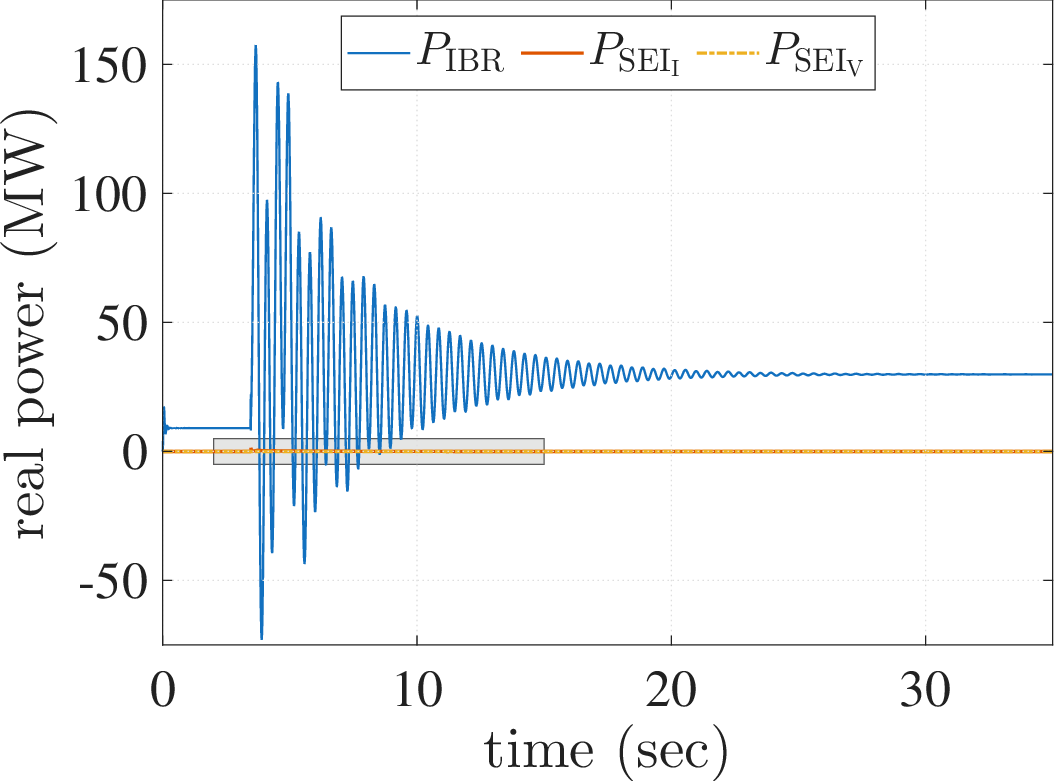}
        \label{fig:Pout_IBR_SEI}
    }\hfill%
    \subfloat[]{
        \includegraphics[width=0.47\columnwidth, height=0.35\linewidth]{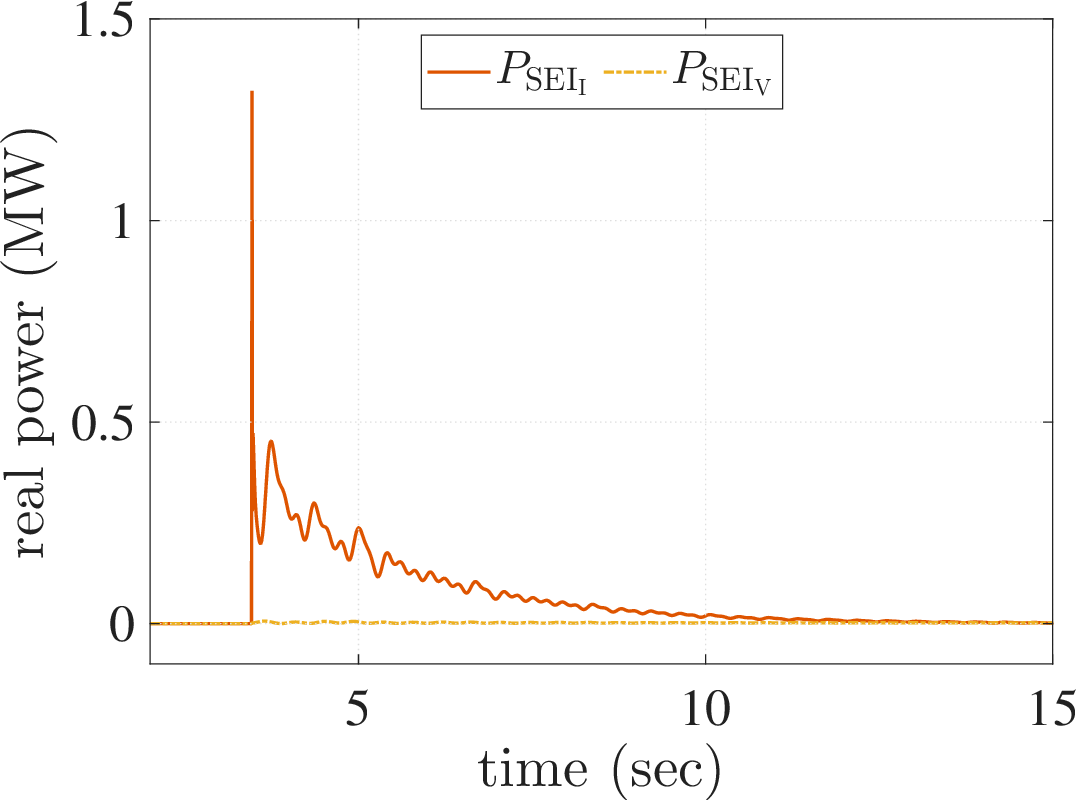}
        \label{fig:Pout_IBR_SEI_zoomed}
    }

    \caption{Real power responses of the IBR at Bus 30 and the SEI-controlled sources: (a) full response; (b) zoomed-in response of the controlled current and voltage sources of the SEI.}
    \label{fig:Pout_IBR_SEI_combined}
\end{figure}

Fig.~\ref{fig:Pout_IBR_SEI_combined}\subref{fig:Pout_IBR_SEI} shows the real power responses of the IBR at Bus 30 and the three-phase shunt current source and three-phase series voltage source of the SEI, denoted by $P_{\mathrm{IBR}}$, $P_{\mathrm{SEI_{I}}}$, and $P_{\mathrm{SEI_{V}}}$, respectively. A zoomed-in view of the responses of the SEI-controlled sources is shown in Fig.~\ref{fig:Pout_IBR_SEI_combined}\subref{fig:Pout_IBR_SEI_zoomed}. The energy associated with the IBR and SEI over an interval $[t_1,t_2]$ is calculated as
    $E_j =
    \int_{t_1}^{t_2} P_j(t)\,\mathrm{d}t,
    \,
    j\in
    \left\{
    \mathrm{IBR},
    \mathrm{SEI_{I}},
    \mathrm{SEI_{V}}
    \right\}$.
Here, $E_{\mathrm{IBR}}$ is the energy produced by the IBR at Bus 30, $E_{\mathrm{SEI_{I}}}$ is the energy consumed by the three-phase shunt current source, and $E_{\mathrm{SEI_{V}}}$ is the energy consumed by the three-phase series voltage source. The total energy consumed by the SEI is $E_{SEI}=E_{SEI_{I}}+E_{SEI_{V}}$ and its percentage relative to the energy produced by the IBR at Bus 30 is calculated as \(\left|\frac{E_{\mathrm{SEI}}}{E_{\mathrm{IBR}}}\right| \times 100\%.\) Table \ref{tab:sei_energy_analysis} presents the results from the energy analysis for the IBR at Bus 30 and controlled sources of the SEI during the transient interval (3.466-25~s) and steady-state interval (25-35~s). The SEI consumes $0.13\%$ and $0.0067\%$ of the energy produced by its host IBR during the transient and steady-state intervals, respectively. These results show that the SEI only consumes a very small amount of energy to stabilize the system when compared to the energy produced by the IBR.

% \begin{figure}[htbp]
%     \centering
%     \includegraphics[width=\linewidth]{Figures/P_IBR_SEI.eps}
%     \caption{Real power responses of the target IBR and the controlled current and voltage sources of the SEI.}
%     \label{fig:Pout_IBR_SEI}
% \end{figure}

% \begin{figure}[htbp]
%     \centering
%     \includegraphics[width=\linewidth]{Figures/P_IBR_SEI_zoomed.eps}
%     \caption{Zoomed-in real power responses of the controlled current and voltage sources of the SEI.}
%     \label{fig:Pout_IBR_SEI_zoomed}
% \end{figure}

%-------------------------------------------
% \begin{figure}[htbp]
%     \centering

%     \begin{minipage}[b]{0.49\linewidth}
%         \centering
%         \includegraphics[width=\linewidth]{Figures/P_IBR_SEI.eps}

%         \vspace{2pt}
%         \footnotesize (a)
%         \label{fig:Pout_IBR_SEI}
%     \end{minipage}
%     \hfill
%     \begin{minipage}[b]{0.49\linewidth}
%         \centering
%         \includegraphics[width=\linewidth]{Figures/P_IBR_SEI_zoomed.eps}

%         \vspace{2pt}
%         \footnotesize (b)
%         \label{fig:Pout_IBR_SEI_zoomed}
%     \end{minipage}

%     \caption{(a) Real-power responses of the target IBR and the controlled current and voltage sources of the SEI; (b) Zoomed-in real-power responses of the controlled current and voltage sources of the SEI.}
%     \label{fig:Pout_IBR_SEI_combined}
% \end{figure}

%----------------------------------

\begin{table}[t]
    \centering
    \caption{Energy Analysis of the IBR at Bus 30 and its SEI}
    \label{tab:sei_energy_analysis}
    \renewcommand{\arraystretch}{1.15}
    \setlength{\tabcolsep}{4pt}
    \resizebox{\columnwidth}{!}{%
    \begin{tabular}{c c c c c}
        \hline
        \textbf{Time period (s)}
        & $\boldsymbol{E_{\mathrm{IBR}}}$ \textbf{(kWh)}
        & $\boldsymbol{E_{\mathrm{SEI_{I}}}}$ \textbf{(kWh)}
        & $\boldsymbol{E_{\mathrm{SEI_{V}}}}$ \textbf{(kWh)}        
        & $\left|\boldsymbol{E_{\mathrm{SEI}}/E_{\mathrm{IBR}}}\right|$
          \textbf{(\%)} \\
        \hline
        $3.466$--$25$ 
        & $190.33$
        & $0.227$
        & $0.013$
        & $0.13$ \\
        
        $25$--$35$
        & $82.98$
        & $-3.151\times10^{-6}$
        & $0.006$
        & $0.0067$ \\
        \hline
    \end{tabular}%
}
\end{table}

\section{Conclusion}
\label{sec:concl}

This paper proposes a non-intrusive SEI to mitigate adverse interactions caused by the interconnection of IBRs with transmission systems. The SEI uses local terminal measurements and the $\mathcal{L}_2$ gain of the IBR to make the IBR dynamics seen by its host grid output-feedback passive, without modifying the IBR's internal controls. Detailed EMT simulations of a modified IEEE 39-bus system in PSCAD show that the SEI installed at the terminals of the IBR suppresses the growing oscillations after its interconnection to the transmission system. The SEI has a low energy requirement of only 0.13\% and 0.0067\% of the energy produced by its host IBR during the transient and steady-state periods, respectively, to stabilize the system. Future work will focus on the power electronic realization of the SEI and evaluating its performance over a wide range of operating scenarios.

% \section*{Acknowledgment}

\bibliography{references}

\end{document}